%% file: main.tex
\documentclass[twocolumn]{aastex701}

\usepackage{enumitem}
\usepackage{float}
\usepackage{xspace}
\usepackage{bm}
\usepackage{subcaption} 
\usepackage{comment}
\input{commands}

\input{eridanus_vi_macros}

\reportnum{FERMILAB-PUB-26-0853-PPD}

\begin{document}

\title{Diving Deeper into the Mythical River Eridanus:\\
Discovery of the Outer Halo Milky Way Satellite Eridanus VI in Euclid DR1}
 \input{authors}

\begin{abstract}
We present the discovery of a Milky Way satellite, \satname (\Iau), identified with data from {\it Euclid} Data Release 1 (DR1). 
The system was discovered with a statistical significance of $8.7\sigma$ in the $I_E$ and $H_E$  bands through a likelihood-based search across the DR1 footprint. 
We reprocess the {\it Euclid} images in the vicinity of \satname  with the \texttt{DOLPHOT} package to obtain deeper photometry, which we use to perform a simultaneous fit of the structural parameters of \satname.
We find that it is a faint (\MvMartin\magn) Milky Way satellite system comprised of an old, metal-poor stellar population ($\tau >10.2\Gyr$; $\rm{[Fe/H]_{iso}}<-2.45\dex$).
The object's size (\PhysicalSizeRadial\pc) and surface brightness (\SurfaceBrightnessMartin\,$\magn\asec^{-2}$) are similar to confirmed ultra-faint dwarf galaxies (UFDs).
At a distance of \Distance\kpc, it is the most distant Milky Way UFD discovered by {\it Euclid} to date, and is also among the most distant Milky Way satellites.
The discovery of four new Milky Way satellites in {\it Euclid} DR1 confirms the effectiveness of high angular resolution wide-field space-based imaging for identifying and characterizing faint satellites.

\end{abstract}

\section{Introduction}
\setcounter{footnote}{1}
\renewcommand{\thefootnote}{\fnsymbol{footnote}}

Ultra-faint dwarf galaxies (UFDs) are old ($\tau \sim 12\Gyr$), metal-poor ($\rm [Fe/H]\sim -2$),  systems that occupy the faint end ($L_\star < 10^5L_\odot$) of the  galaxy luminosity function \citep{2019ARA&A..57..375S}.
Their high dark matter content and relatively simple evolutionary histories make them ideal laboratories for studying galaxy formation, evolution, and the nature of dark matter
\citep{doi:10.1126/science.1148666, 2017ARA&A..55..343B}.
Over the last two decades, ground-based wide-field digital surveys such as the Sloan Digital Sky Survey \citep[SDSS;][]{york2000}, Dark Energy Survey \citep[DES;][]{abbott2016}, the DECam Local Volume Exploration Survey \citep[DELVE;][]{drlicawagner2021}, Pan-STARRS1 \citep[PS1;][]{2016arXiv161205560C}, and the Ultraviolet Near Infrared Optical Northern Survey \citep[UNIONS;][]{Gwyn_2025} have led to the discovery of $\sim 60$ new Milky Way (MW) satellite systems. 
The number of MW satellites continues to rise with the advent of data from more recent next-generation surveys.
For example, commissioning data from the Rubin Observatory's Legacy Survey of Space and Time \citep[LSST;][]{2019ApJ...873..111I} revealed the presence of two new satellite systems around the MW \citep{Pai_2026, 2026arXiv260802601C}.

However, many studies (e.g. \citealt{jethwa2018, Nadler:2020, 2022MNRAS.516.3944M, 2025OJAp....8E..89T, 2026A&A...714A.240R}) suggest that the census of the MW satellite population remains incomplete, 
with potentially hundreds of fainter and more distant systems yet to be discovered. 

Against this backdrop, the arrival of the space-based, wide-field optical and near-infrared survey from the {\it Euclid} mission offers an unprecedented opportunity to discover and characterize the faint, compact and distant systems that are challenging to study with ground-based facilities due to atmospheric seeing.
Data from the {\it Euclid} Data Release 1 (DR1) Wide Survey \citep{2022A&A...662A.112E} have already enabled the characterization of the resolved stellar populations of fifteen MW satellites for the first time. 
Five of these galaxies were newly discovered, three of which have been identified as MW satellites, while the remaining twelve are local-volume dwarfs, the most distant of which lies at $D_\odot \sim 5.5\Mpc$ \citep{Gatto:2026}.
The properties of the three new MW satellites -- Eridanus~V, Ursa~Minor~II \citep{Gatto:2026} and Fornax-7 \citep{2026arXiv260914535S} -- lie at the extremes of the known population.
They have extremely low luminosities of $M_V = -1.45\magn,\,2.0\magn$ and $0.51\magn$ respectively. 
They are also remarkably compact, with physical sizes of $r_{1/2}= 12\pc,\,13\pc$ and $5\pc$ 
respectively placing all of them in a regime where star cluster–dwarf galaxy confusion is maximized \citep[e.g.,][]{2026arXiv260217652C}.
These discoveries demonstrate the ability of {\it Euclid} to uncover extreme systems which are currently unreachable by ground-based photometry.

Here, we report the discovery of \satname (\Iau), a faint and distant MW satellite located at $(\alpha_{2000}, \delta_{2000}) = (65.10\degrees, -32.83\degrees)$ and identified in {\it Euclid} DR1 \citep{2026arXiv261116510E}. 
The paper is structured as follows. 
We describe the data, search and discovery in Section~\ref{sec:discovery}. 
The morphological characterization is discussed in Section~\ref{sec:morphology}.
We list all of the validation tests performed to verify the discovery in Section~\ref{sec:tests}.
We discuss the implications of \satname and the prospects for the future in Section~\ref{sec:discussion}.

\section{Data and Discovery}
\label{sec:discovery}
\subsection{{\it Euclid} Data}
\label{sec:data}
We use data from the Wide Survey (EWS) component of {\it Euclid} DR1, queried via the Infrared Science Archive (IRSA) where the data are stored in Hierarchical Adaptive Tiling Scheme (HATS) format \citep{ivoa:NOTE:2025:HATS}.
The DR1 footprint covers $\sim 1900\deg^2$ of the sky in four bands ($I_E, Y_E, J_E, H_E$) and reaches a $5\sigma$ depth of $\sim26.7\magn$ in $I_E$, and $\sim24.4\magn$ in $Y_E,J_E, H_E$ \citep{2026arXiv261116510E}. 

We use the following configuration for the search described in Section~\ref{sec:search}.
We use \texttt{FLUX\_VIS\_TO\_\{BAND\}\_TEMPLFIT} photometry for the $I_E$ band and the \texttt{FLUX\_\{BAND\}\_TEMPLFIT} photometry for the infrared bands taken from the MER catalogs \citep{2026arXiv261117832E}.
To correct for dust extinction, we use $E(B-V)$ values from the  \citet{schlegel1998} dust maps queried with the Python package \texttt{dustmaps} \citep{dustmaps}.
We calculate $R_b$ values using the extinction curve from \citet{cardelli1989} assuming a flat spectral energy distribution, assuming $R_V=3.1$.
We obtain the following $R_b$ values: $R_I=1.83$, $R_Y=0.98$, $R_J=0.60$ and $R_H=0.31$.
These coefficients include the correction from \citet{schlafly2011}.
We select stars using the method prescribed by \citet{Gatto:2026}, using a cut of $\texttt{POINT\_LIKE\_PROB} > 0.05$ combined with a polygon selection with the following vertices  $(-1.5, -1.5), (-1.5, -0.4), (0.9, 0.8), (1.4, 0.8), \\(1.4, -0.4), (0.9, -0.4)$ defined in the $(I_E-H_E)$ vs.\ $(Y_E-H_E)$ color--color space.
We also apply the following quality cuts: $\texttt{SPURIOUS\_FLAG} = 0$, $\texttt{SPURIOUS\_PROB} < 0.2$ and $\texttt{DET\_QUALITY\_FLAG} = 0$.

\subsection{Dwarf Search}
\label{sec:search}

We search for spatial overdensities in the stellar catalog that are consistent with old, metal-poor stellar populations. Specifically, we employ the \texttt{ugali} \citep{Bechtol15, drlicawagner2020} search algorithm. 
The algorithm utilizes a likelihood-based approach that first assumes a dwarf galaxy model with a \citet{plummer1911} spatial distribution and a magnitude distribution generated from old, metal-poor PARSEC v1.2S isochrones \citep{marigo2017, bressan2012,chen2014,chen2015}.\footnote{The isochrones are generated using the `Euclid VIS+NISP' bandpasses from \url{https://stev.oapd.inaf.it/cmd_3.9/photsys.html}} 
We use the \citet{chabrier2001} initial mass function to populate the isochrones.
\texttt{ugali} then calculates the membership probability of each star from an unbinned Poisson likelihood based on its spatial position, photometry, and color. 
To search for candidates, it compares the galaxy model against a null background model estimated empirically from objects in a surrounding annulus and calculates a test statistic, ${\mathrm{TS}}$\footnote{We convert the TS to a Gaussian significance assuming that the TS follows a $\chi^2$ distribution with 5 degrees of freedom for the search.}, based on the likelihood ratio between the two models.
The code retains most of the configurations used to search for dwarf galaxies in DELVE (e.g. \citealt{Tan:2026ApJ..1000...46T, Overdeck:2026arXiv260609975O}) and Rubin \citep{Pai_2026, 2026arXiv260802601C}, but uses the  {\it Euclid} $I_E$ and $H_E$ bands.

We recover all previously known UFDs and GCs from the Local Volume Database \citep[LVDB;][]{2025OJAp....8E.142P} within the {\it Euclid} DR1 footprint with extremely high significances ($\rm{TS} \gtrsim1000\, (31\sigma)$), with the two exceptions of Tucana~III and Tucana~IV with slightly lower significances ($\rm{TS} \sim485\, (21\sigma)$ and $\sim255\, (15\sigma)$ respectively) due to the larger sizes of these systems.
We also recover the new {\it Euclid} discoveries, with the exception of Fornax-7, which lies $\sim$1.1$^\circ$ from 
the center of the Fornax dwarf spheroidal galaxy. 
Contamination of the background annulus by Fornax member stars at a similar distance suppresses the detection 
significance of Fornax-7.
The significances of the new {\it Euclid} discoveries are $\rm{TS} = 120.2\,(10.1\sigma)$ and $\rm{TS} = 197.4\,(13.3\sigma)$ for Eridanus~V and Ursa Minor~II respectively. 

\begin{figure}[t!]
    \centering
    \includegraphics[width=1\columnwidth]{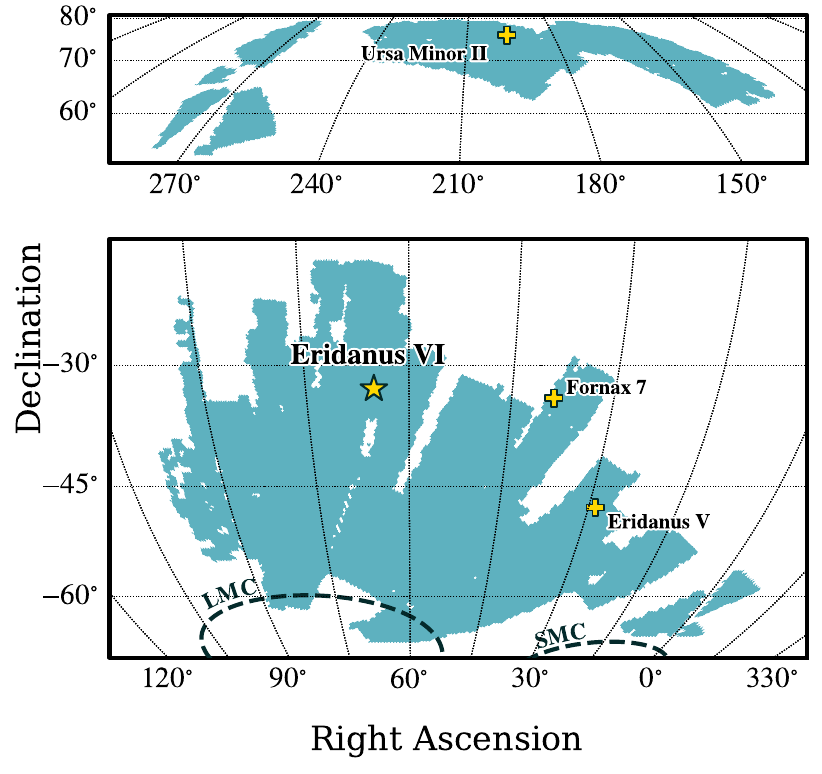}
    \caption{
    Maps of the northern and southern portions of the {\it Euclid} DR1 footprint. 
    Note that the axes are not shared.
    The three UFDs discovered in \citet{Gatto:2026} are shown with yellow $+$ markers, and \satname is marked with a yellow star.
    The dashed circles mark a $10\degree$ and $6\degree$ radius around the Large and Small Magellanic Clouds respectively.
    } 
    \label{fig:footprint}
\end{figure}

Among the previously unidentified candidates, one at $(\mathrm{RA}, \mathrm{Dec.}) \sim (65.10^\circ, -32.83^\circ)$ with ${\mathrm{TS}}= 92.8\, (8.7\sigma)$, emerged as particularly promising. Based on its extended size and surface brightness (see Section~\ref{sec:characterization}), we classify the candidate as a likely dwarf galaxy.
Following established convention, we name the satellite after the constellation in which it resides and designate it \satname\footnote{After Eridanus \citep{1977A&A....61L..31C}, Eridanus~II, Eridanus~III \citep{Bechtol15, Koposov_2015}, Eridanus~IV \citep{2021ApJ...920L..44C} and Eridanus~V \citep{Gatto:2026}.} (\Iau). 
Figure~\ref{fig:footprint} shows the DR1 footprint, along with \satname and the three other newly discovered UFD candidates.

\section{Morphological Characterization}

\label{sec:morphology}
\subsection{\texttt{DOLPHOT} Photometry}
\label{sec:dolphot}
\citet{2026arXiv261110127W} present a new Euclid-compatible implementation of \texttt{DOLPHOT}, a descendant of \texttt{HSTPHOT} \citep{2000PASP..112.1383D, 2016ascl.soft08013D}, that can recover stars approximately $1$--$1.5\magn$ fainter than those detected by the {\it Euclid} MER processing.
Motivated by these results, we apply \texttt{DOLPHOT v3.1}\footnote{\url{http://americano.dolphinsim.com/dolphot/}} to all of the {\it Euclid} imaging of \satname to obtain deeper resolved-star photometry.
We reprocess all {\it Euclid} $I_E$ and $J_E$ band images within a $1\degrees$ separation from the centroid coordinates of \satname.
We use the same two-pass format and default settings specified in \citet{2026arXiv261110127W} for the reprocessing. 
We perform a few tests to validate our stellar sample from \texttt{DOLPHOT}, which are specified in Appendix~\ref{app:dolphot}.

\begin{figure}[t!]
    \centering
    \includegraphics[width=1\columnwidth]{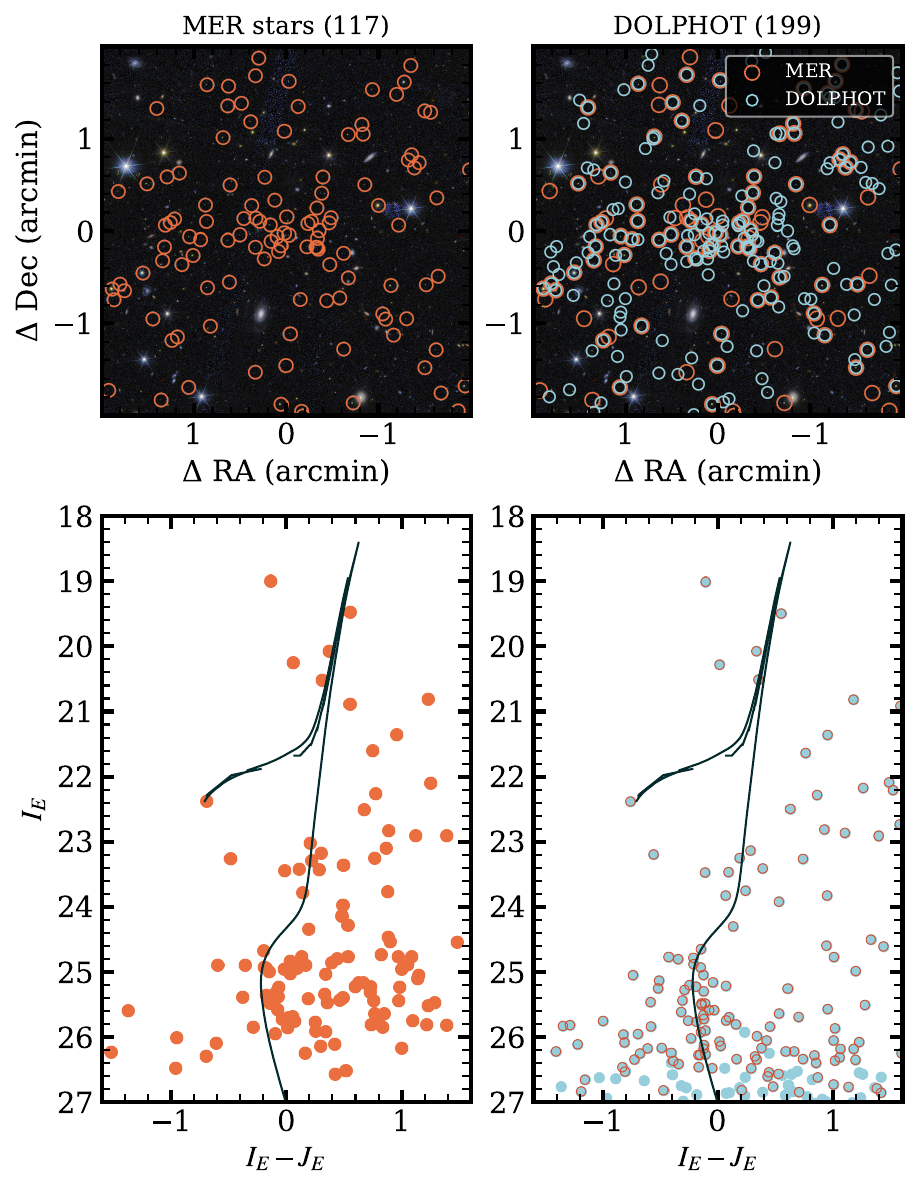}
    \caption{
    Color--magnitude diagrams (CMDs) of the stellar catalogs extracted from the {\it Euclid} MER and \texttt{DOLPHOT} photometry of \satname. 
    The top panels show $4\arcmin\times4\arcmin$ cutouts of the {\it Euclid} imaging, with sources selected from the MER and \texttt{DOLPHOT} catalogs overlaid in orange and cyan, respectively. 
    The bottom panels show the corresponding CMDs of the selected sources.
    Points with orange outlines in the \texttt{DOLPHOT} CMD were matched to {\it Euclid} MER stars.
    \texttt{DOLPHOT} detects 199 stars compared to 117 stars from MER within this region.    } 
    \label{fig:dolphot}
\end{figure}

We select the final star sample with the following cuts: $\texttt{type}\leq2$ (good or faint stars), $|\texttt{sharp\_I}| \leq 0.2$, $\texttt{round\_I} < 0.2$, $\texttt{snr\_I} \geq 5$.
We also exclude stars that are measured to be on the extended light from background galaxies.
Within a $4\arcmin\times4\arcmin$ square centered on the centroid of \satname, the \texttt{DOLPHOT} catalog recovers 199 stars, compared to 117 stars in the {\it Euclid} MER catalog. 
Figure~\ref{fig:dolphot} compares the color--magnitude diagrams (CMDs) of the two catalogs and shows the {\it Euclid} imaging with the recovered stars overlaid.

\begin{figure*}[t!]
    \centering
    \includegraphics[width=\textwidth]{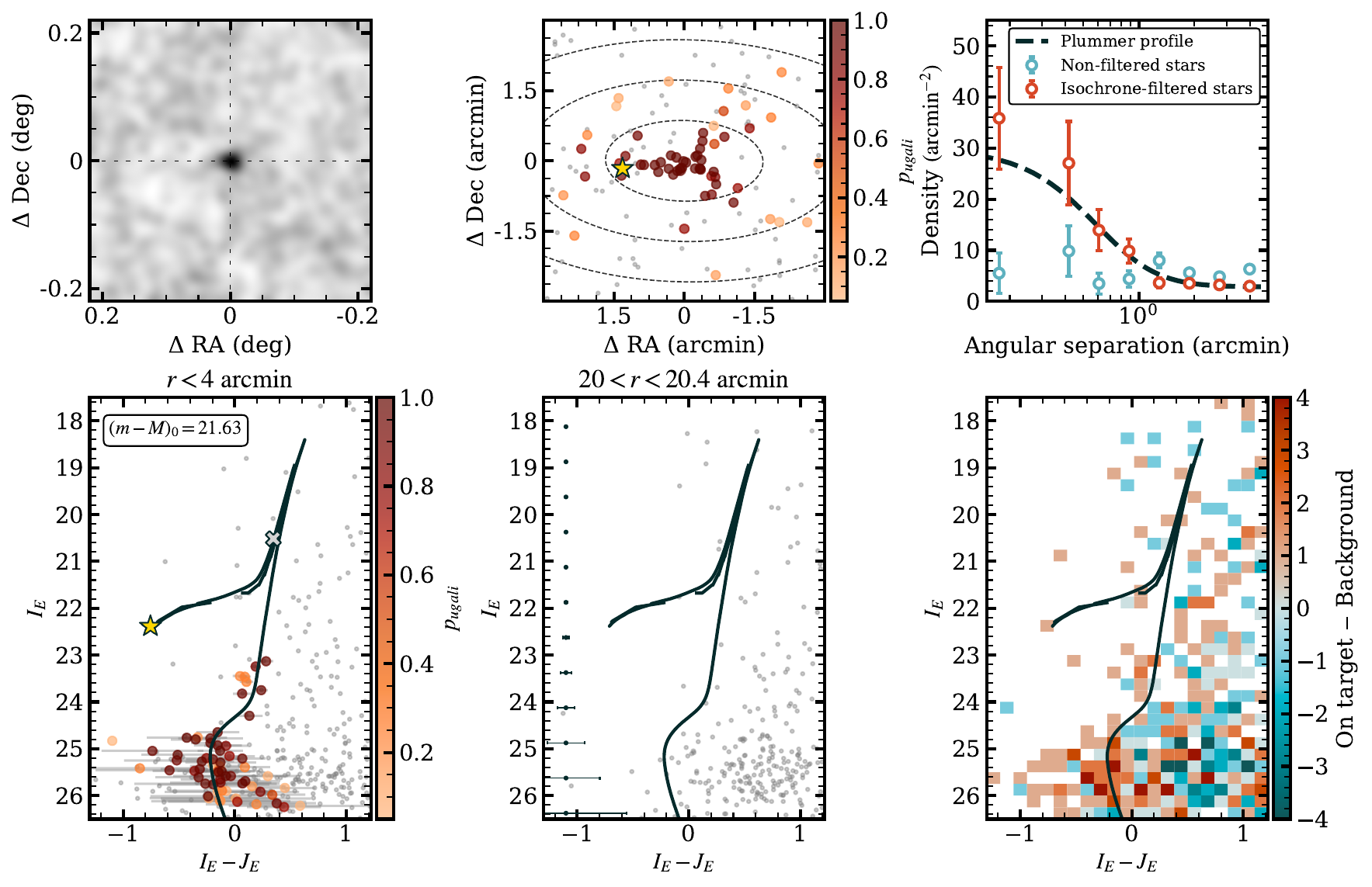}
    \caption{
    Diagnostic plots for \satname. 
    The top left panel shows an isochrone filtered smoothed stellar density map centered on the object.
    The top center panel shows the spatial distribution of stars around the object. 
    Stars with \texttt{ugali} membership probabilities of $p>0.05$ are shown in color, while those with lower probabilities are shown in gray.
    The candidate member blue horizontal branch (BHB) star is marked with a gold star, and is discussed in Appendix~\ref{app:des}.
    The ellipses show $[2,4,6]\times a_h$.
    The top right panel shows the radial density profile of isochrone-matched stars (orange) and stars that were not selected by the isochrone (light blue).
    The dashed black line shows the best-fit Plummer profile.
    The bottom left panel shows the ``on target" color--magnitude diagram (CMD) for stars within a $4\amin$ radius of the centroid of \satname, overlaid with the best-fit isochrone.
    The light-gray $\times$ marker along the red giant branch (RGB) shows a star with $p>0.05$ which is a likely foreground star due to its large {\it Gaia} DR3 proper motions.
    The colored points (with gray error bars) show stars with \texttt{ugali} membership probabilities $p>0.05$.
    The bottom middle panel shows the ``background" CMD, made from stars between an annulus of $20\amin<r<20.4\amin$.
    The bottom right panel shows a Hess diagram made from the two CMDs.
    } 
    \label{fig:diagnostics}
\end{figure*}

\subsection{Simultaneous Parameter Fit}
\label{sec:characterization}
To measure the structural parameters of \satname, we use the same maximum-likelihood based \texttt{ugali} codebase employed in the search. 
To reduce computation time during the wide-area dwarf galaxy search, we had initially adopted a simplified, restricted model with a radially symmetric Plummer profile and a single fixed isochrone. 
However, here we use a more flexible galaxy model and perform a Markov Chain Monte Carlo (MCMC) analysis using \texttt{ugali} to estimate the morphological and isochrone parameters of \satname.

We model the stellar distribution of \satname with an elliptical \citet{plummer1911} profile, with the free parameters described by the centroid coordinates ($\alpha_{J2000}, \delta_{J2000}$), angular semi-major axis length ($a_h$), ellipticity $\epsilon$, and the position angle (PA) of the major
axis (defined East of North).
To model the stellar population of \satname, we adopt the \citet{Dotter:2016} isochrones with three parameters -- the age ($\tau$), metallicity ($Z$) and the distance modulus ($(m-M)_0$). 
Note that we use different isochrones from the search as we observe that using these isochrones results in the highest \texttt{ugali} significance of the MCMC fit.
For luminosity estimates, we also fit the stellar richness, $\lambda$, which estimates the  total number of stars in the system. 
In total, we fit nine parameters ($\alpha_{J2000},\, \delta_{J2000},\, a_h,\, \epsilon,\, {\rm PA},\, \tau,\, Z,\, (m - M)_0,\, \lambda$), sampling their posterior distributions using the \texttt{emcee} package. 
We run the MCMC with 20 walkers for 8,000 steps, following an initial burn-in of 1,000 steps.
We perform additional tests with different MCMC configurations to ensure the robustness of the fitted parameters, which are outlined in Section~\ref{sec:tests}.

We derive additional properties from these fitted quantities.
For example, from the angular semi-major axis length, $a_h$, we obtain the azimuthally averaged angular half-light radius ($r_h = a_h \sqrt{1 - \epsilon}$). 
Using the distance modulus, we obtain the heliocentric distance, $D_\odot$, and derive the azimuthally averaged physical half-light radius (in parsecs), $r_{1/2}$. 
We estimate $M_V$ and its associated uncertainties following the prescription of \citet{2008ApJ...684.1075M}, and use it to derive the $V$-band luminosity $L_V$.
We also derive the stellar mass, $M_*$, by assuming a stellar mass-to-light ratio of $M_*/L_V = 2$ \citep{2019ARA&A..57..375S}. 
We summarize the inferred parameter values in Table \ref{tab:properties}, with parameter estimates and uncertainties based on the median and 16th/84th percentiles of the marginalized posterior distributions, which can be seen in Appendix~\ref{app:mcmc}.

Figure~\ref{fig:diagnostics} shows a set of six diagnostic plots for \satname. 
The top left panel is an isochrone filtered smoothed stellar density map showing the overdensity corresponding to \satname, the top middle panel shows the spatial distribution of stars in the vicinity of \satname, and the top right panel shows the radial density profile.
The bottom left panel shows the color--magnitude diagram (CMD) for \satname, the bottom middle panel shows the CMD of the background and the bottom right panel shows a Hess diagram (showing the difference of the two CMDs).
We discuss the candidate blue horizontal branch (BHB) star marked with a gold star in Appendix~\ref{app:des}.

\begin{deluxetable}{llcc}
\tablewidth{0pt}
\tablecaption{Best-fit morphological properties of \satname (\Iau) \label{tab:properties}}
\tablehead{\colhead{Parameter} &\colhead{Description} & \colhead{Value} & \colhead{Unit}}
\startdata
$\alpha_{\mathrm{J2000}}$ & Right Ascension & $65.100 \pm 0.002$ & $\deg$ \\
$\delta_{\mathrm{J2000}}$ & Declination & $-32.830 \pm 0.001$ & $\deg$ \\
$r_h$ & Angular Half-Light Radius & $0.60^{+0.11}_{-0.10}$ & $\amin$\\
$r_{1/2}$ & Physical Half-Light Radius & $37^{+8}_{-7}$ & $\pc$  \\ 
$\epsilon$ &  Ellipticity & $0.49^{+0.11}_{-0.14}$ & \nodata  \\
P.A.  & Position Angle & $89^{+11}_{-10}$ & $\deg$ \\ 
$(m-M)_0$ & Distance Modulus$^a$ & $21.63^{+0.19}_{-0.19}\,(\text{stat.}) \,{\pm\, 0.10}\,(\text{sys.})$ & $\magn$ \\
$D_\odot$ & Heliocentric Distance$^a$ & $211^{+20}_{-17}$ & $\kpc$\\ 
$\tau$ & Age$^b$ & $>10.2$ & $\Gyr$ \\
$Z\, (\rm{[Fe/H]})$ & Isochrone Metallicity$^b$  & $<0.00005\, (<-2.45)$ & \nodata ($\dex$) \\
$M_V$ & Absolute $V$-band Magnitude & $-1.8^{+0.5}_{-0.7}$ & $\magn$ \\ 
$\mu_{V, {1/2}}$ & Surface Brightness & $29.6^{+0.7}_{-0.8}$ & $\magn\asec^{-2}$ \\
$L_V$ & $V$-band Luminosity & $450^{+410}_{-170}$  & $L_\odot$  \\
$M_*$ & Stellar Mass & $900^{+820}_{-340}$ & $M_\odot$  \\
$N_\star$ & Number of Stars$^c$ & $45^{+7}_{-7}$ & \nodata \\
\hline
\enddata
\tablenotetext{a}{\centering We add a systematic of $0.1\magn$ to account for the uncertainty arising from the isochrone modelling following \citet{DrlicaWagner15}.}
\tablenotetext{b}{\centering The age and metallicity posteriors were distributed against the allowed MCMC bounds. 
We therefore quote the 84\% credible lower/upper limits.}
\tablenotetext{c}{\centering Above a magnitude limit of $I_E<26\magn$.}
\end{deluxetable}

\begin{figure}[h!]
    \centering
    \includegraphics[width=\columnwidth]{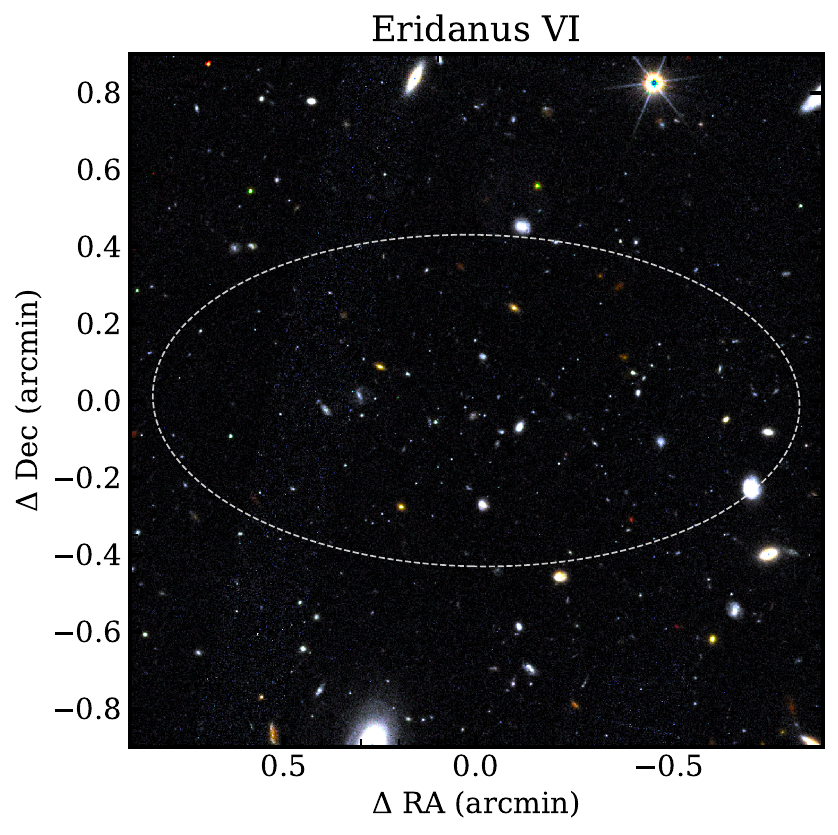}
    \caption{
    A $1.8\amin\times1.8\amin$ MER cutout of \satname made using the \texttt{eummy} Python package (\url{https://github.com/schirmermischa/eummy}).
    The dashed ellipse marks the 1 half-light radius contour.
    } 
    \label{fig:cutout}
\end{figure}

\section{Robustness of the Detection}
\label{sec:tests}

\satname is one of the most distant UFDs observed to date, and there are few facilities capable of reaching comparable depths to {\it Euclid} to provide additional independent data to corroborate its discovery.
With this in mind, here we list the tests performed to exclude potential systematics, and provide additional evidence for the existence of \satname.

\subsection{Validation Tests}
\begin{enumerate}
    \item \textbf{Search Algorithm:}
    To avoid relying on a single search algorithm, we run searches with the \texttt{simple} search algorithm \citep{Bechtol15, 2025OJAp....8E..89T}, as was done in \citet{Pai_2026} and \citet{2026arXiv260802601C}, with the search configuration adapted to use {\it Euclid} bands, data and isochrones.
    The \texttt{simple} search algorithm compares the number of isochrone-matched stars within an aperture of a fixed radius to an empirically measured background over a grid of coordinates and distance modulus.
    It calculates the Poisson significance $\texttt{SIG}$ at each gridpoint.
    The \texttt{simple} search in the $I_E$ and $H_E$ bands recovers \satname with a significance of $\texttt{SIG} = 9.9$.
    
    \item \textbf{Band Dependence:} 
    To exclude band-dependent systematics, we run three \texttt{ugali} searches using $I_E-H_E$, $I_E-J_E$ and $J_E-H_E$ colors.
    The resulting significances are $I_E-H_E: \rm{TS} = 92.8\,(8.7\sigma)$, $I_E-J_E: \rm{TS} = 81.2\,(8.0\sigma)$ and $J_E-H_E: \rm{TS} = 39.8\,(5.1\sigma)$.
    The lower significances in $J_E-H_E$ are expected due to the shallower depth of the two bands, but the recovery of the object independent of the $I_E$ band excludes the possibility of an $I_E$ band specific systematic.
    
    \item \textbf{Star--Galaxy Separation:}
    To assess whether the detected overdensity is sensitive to the choice of star--galaxy separation, we run \texttt{ugali} searches in the $I_E-H_E$ bands using two different star--galaxy separation criteria. 
    Using the cut adopted by \citet{2026A&A...711A..37Z}, \texttt{-3.25 < MUMAX\_MINUS\_MAG < -2.65 \& ELLIPTICITY < 0.2}, we recover \satname with a significance of $\rm{TS} = 123.4\,(10.2\sigma)$. 
    Using the alternative criterion, \texttt{POINT\_LIKE\_PROB > 0.5}, we recover \satname with a significance of $\rm{TS} = 65\,(7\sigma)$.
    The lower significance is expected for the latter cut, since it selects a very pure sample, trading off completeness at the faint end.
    
    \item \textbf{Morphology Fits:} To test the robustness of our structural parameter estimates, we first perform MCMC fits excluding the horizontal branch (HB), thereby preventing the inferred distance from being driven by the candidate BHB star (cf. Figure~\ref{fig:diagnostics}).
    We then repeat the fits using three different isochrone libraries to assess potential systematics arising from the choice of stellar evolution models. 
    Specifically, we use two PARSEC isochrone sets \citep{marigo2017, bressan2012} and a third based on MESA \citep{Dotter:2016}. 
    In all cases, we recover the fitted parameters within their $1\sigma$ uncertainties. 
    Finally, we repeat the MCMC fits using both the {\it Euclid} MER and \texttt{DOLPHOT} catalogs and find that the resulting structural parameters are consistent within $1\sigma$.
     
    \end{enumerate}

    \subsection{Other Corroborating Evidence}
    The CMD and isochrone-filtered density map provide compelling evidence in favor of \satname being a genuine MW satellite. 
    Nevertheless, given the faintness and distance of the system, which hinder independent confirmation through follow-up observations, we examine several additional lines of evidence to further assess the robustness of its identification.
    
    \begin{enumerate}
     
    \item \textbf{Euclid Image:} In addition to the VIS-only sources, we observe a concentration of blue, compact sources in the {\it Euclid} coadded images, similar to those found in the systems discovered by \citet{Gatto:2026}.
    The MER cutout of \satname is shown in Figure~\ref{fig:cutout}. 
    We note that some of the faint sources visible by eye are absent from both the MER and \texttt{DOLPHOT} catalogs, suggesting that their inclusion could further enhance the detection significance of \satname. 
    We also compare the colors of stars within the diagonal noisy-background stripe (caused by tile gaps; cf. Figure~\ref{fig:cutout}) overlapping \satname with those of stars outside the stripe to ensure that the observed overdensity is not driven by spurious photometry. We find no significant color offset between stars in the two regions.
    
    \item \textbf{DOLPHOT Improvements:} The \texttt{DOLPHOT} pipeline provides improved photometric precision and depth compared to the MER pipeline (cf. Appendix~\ref{app:dolphot}), yielding a color--magnitude distribution of the candidate member stars of \satname that more closely matches the expected stellar population of an old, metal-poor dwarf galaxy. 
    The improved photometry also increases the best-fit \texttt{ugali} significance from $\rm{TS} = 157.6\,(11.2\sigma)$ to $\rm{TS} = 243.5\,(14.9\sigma)$.
    
    \item \textbf{DES Photometry:} We perform a $g-r$ \texttt{ugali} search for \satname using a hybrid catalog that combines DES Year 6 (Y6) photometry with {\it Euclid} star-galaxy classification, recovering the system with a detection significance of ${\rm TS}=45.9$ ($5.6\sigma$) at a distance modulus of $(m-M)_0=21.5\magn$. 
    The detection significance of \satname is limited by the depth of DES, but the recovery of its distance modulus provides encouraging evidence for the robustness of the detection. Furthermore, the DES colors of the potential BHB member of \satname ({\it Euclid} ID: $-651263048328327713$) are consistent with the
    BHB locus, and its implied distance matches that of \satname. 
    The details of the $g-r$ \texttt{ugali} search and the potential BHB star are delineated in Appendix~\ref{app:des}.


    \item \textbf{VIS-only Sources:} As the $I_E$ band is approximately $2.3\magn$ deeper than the $Y_E$, $J_E$, and $H_E$ bands, we expect the fainter member stars of \satname, if it is a genuine stellar system, to produce a compact stellar overdensity detectable exclusively in the VIS data.
    We find a prominent overdensity of VIS-only sources that is spatially and morphologically consistent with \satname. 
    Within $2a_h$ of \satname, we identify 27 stars, compared to an expected background of 1.4 stars estimated from an annulus spanning $0.3^\circ$ to $0.5^\circ$, corresponding to a Poisson significance of $10.3\sigma$.
    This approach is similar to the method that led to the discovery of Fornax-7 \citep{2026arXiv260914535S}.
    
    \item \textbf{Statistical Background Variation:} We also estimate the probability of the stellar overdensity associated with \satname arising purely from fluctuations in the background stellar density.
    We construct an isochrone matched-filter map ($(m-M)_0 = 21.5\magn$) within $10\deg$ of \satname, using \HEALPix pixels of $\nside = 512$ ($\sim 6.9\amin$) and excluding regions around known objects from the LVDB.
    We then fit a split-normal to the distribution of isochrone-filtered stellar counts per pixel to obtain the mean, lower and upper widths of the distribution.
    The pixel containing \satname lies $3.6\sigma$ above the mean background, measured in units of the upper width.

\end{enumerate}

We also cross-match the likely member stars of \satname with the {\it Gaia} DR3 catalog \citep{vallenari2023} to search for a coherent proper-motion signal associated with the system. 
However, due to the faintness of the system, we find only one match in the red giant branch (RGB).
The proper motions of this star are too large to be consistent with a distant outer halo object.
It is marked in Figure~\ref{fig:diagnostics} with a light-gray $\times$ sign.

\section{Discussion and Conclusion}
\label{sec:discussion}

\begin{figure}[h!]
    \centering
    \includegraphics[width=\columnwidth]{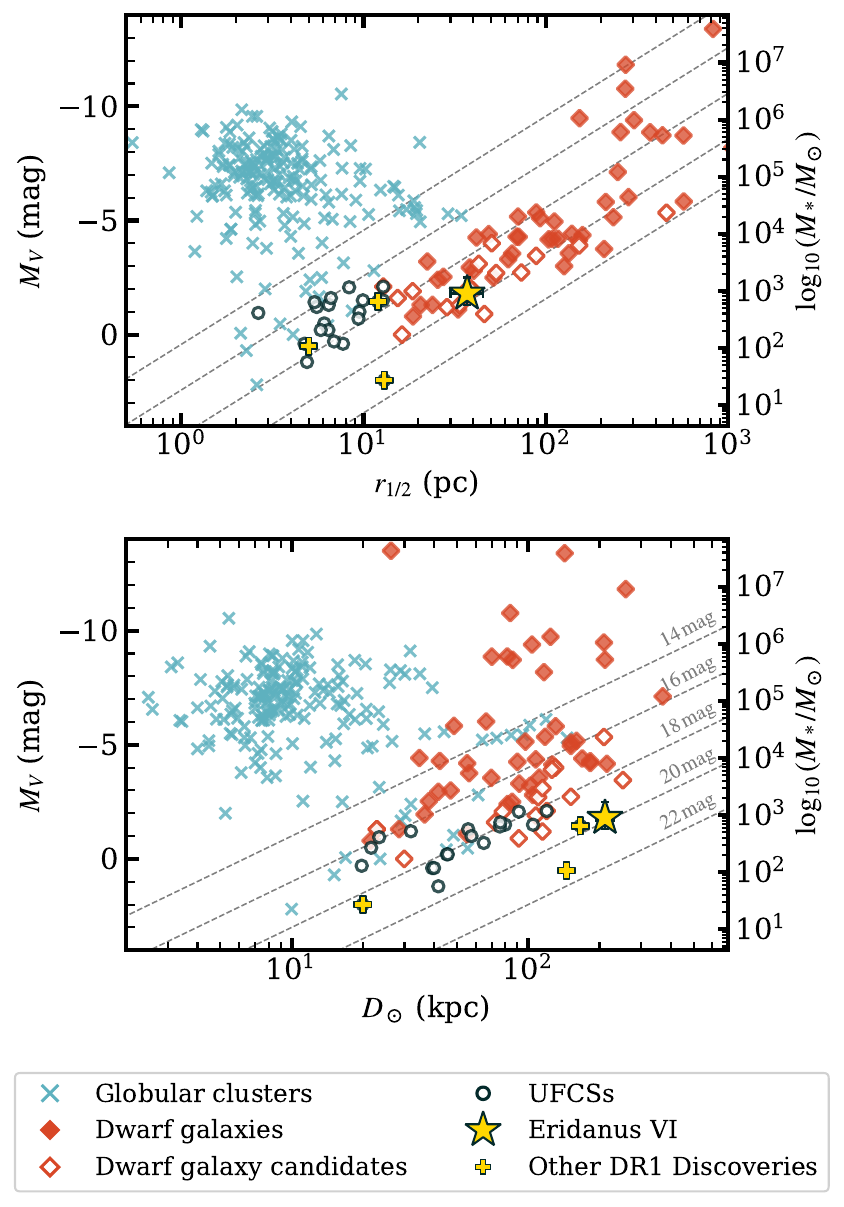}
    \caption{\satname (gold star) plotted on the size-luminosity (top panel) and distance-luminosity (bottom panel) planes compared to other MW satellites.
    The blue $\times$ markers show GCs, the filled and unfilled orange diamonds show confirmed and candidate dwarf galaxies respectively, and the unfilled circles show Ultra-Faint Compact Satellites \citep[UFCSs;][]{2026arXiv260217652C}.
    The three gold $+$ markers show other UFDs discovered with {\it Euclid} DR1 \citep{Gatto:2026}.
    These data are taken from \citet{2025OJAp....8E.142P}.
    The dashed gray lines in the top panel show contours of constant surface brightness (24, 26, 28, 30, 32 $\magn\asec^{-2}$) from top to bottom, while those in the bottom panel show contours of constant apparent $V$-band magnitude.
    } 
    \label{fig:mw_sats}
\end{figure}

We have presented the discovery of a MW satellite \satname (\Iau) identified in {\it Euclid}~DR1 data.  
From the maximum-likelihood fits to its stellar density profile and color–magnitude diagram using photometry derived from the \texttt{DOLPHOT} pipeline, we find that \satname is a faint (\MvMartin\magn), highly elliptical (\Ellipticity; \PhysicalSizeRadial\pc) and extremely distant (\Distance\kpc) system. 

Although distinguishing dwarf galaxies from star clusters remains challenging for many newly discovered Milky Way satellites, the structural properties of \satname place it firmly among candidate and confirmed UFDs (Figure~\ref{fig:mw_sats}).
In particular, its half-light radius of \PhysicalSizeRadial\pc and surface brightness of $\SurfaceBrightnessMartin\magn\asec^{-2}$ place it in the regime where nearly all known MW satellites have been confirmed as dwarf galaxies rather than star clusters ($r_{1/2} > 15$~pc and $\mu_{V,1/2}  >26.5\magn\asec^{-2}$; see discussion in \citealt{2026arXiv261007182C}).

\satname is one of the most distant MW satellites discovered to date.
The other UFDs that lie at similar distances ($\sim200\kpc$--$370\kpc$) are, in order of increasing distance, Bo\"{o}tes~IV, Pegasus~III, Cetus~III and Eridanus~II; all of these UFDs were discovered in ground-based surveys.
Among these satellites, \satname is the most compact and the faintest.
Cetus~III is the closest in terms of size and luminosity at $r_{1/2}\sim42\pc$ and $M_V\sim-3.5$, however the others are much larger and brighter ($r_{1/2}\sim80\pc$--$270\pc$; $M_V\sim-4.2\magn$--$-7.1\magn$).
\satname therefore serves as a promising example of the kinds of MW satellites that are expected to be found by {\it Euclid} in the future.

The effort required to demonstrate that \satname is a real MW satellite rather than a chance alignment of stars highlights a broader challenge in the era of deeper, more uniform, multi-band surveys.
While these data have enabled the discovery of increasingly faint and extreme systems, they also pose two challenges.
First, search algorithms produce a significant number of false-positive or inconclusive candidates at lower detection significances \citep{2026ApJ..1000...87T}, precisely where the most extreme systems are expected to be found. 
There is therefore an increasing need for independent data to corroborate the validity of these candidates. 
This, in turn, highlights a second challenge: confirming the existence of these systems and characterizing their properties requires follow-up observations of comparable or greater depth. 
With the unprecedented depths that wide-field surveys are expected to reach in the coming years, very few facilities will be capable of meaningfully improving upon these data through follow-up observations. 

Avenues for supporting evidence such as proper motions of candidate member stars have also become increasingly difficult to find due to the large distances of these systems, and often rely on the presence of stars in the red-giant branch or the horizontal branch.
Spectroscopic observations, which serve as another form of independent evidence, may also become challenging due to the low luminosities and large distances of these systems.
For example, recent forecasts for the resolvability of stellar velocity dispersions in UFDs with current spectroscopic facilities suggest that \satname is too faint and distant for its velocity dispersion to be reliably resolved \citep{Thibodeaux:2026ipf}. Even with forthcoming spectroscopic instruments such as VLT/MOONS \citep{2020Msngr.180...10C}, we expect to obtain spectra for only a handful of the brightest candidate member stars. As {\it Euclid} is expected to uncover more systems with luminosities and distances comparable to those of \satname, dedicated spectroscopic capabilities on larger telescopes, such as the Extremely Large Telescope (ELT) with its MOSAIC instrument \citep[ELT/MOSAIC;][]{2023ConPh..64...47P, 10.1117/12.3019047}, will be essential for measuring the velocity dispersions of these systems.

In the near future, \satname is expected to be observed by the Nancy Grace Roman Space Telescope's High-Latitude Wide-Area Survey \citep[HLWAS;][]{2025arXiv250510574O}. 
Roman observations may provide an opportunity to further assess the nature of the overdensity through deeper and higher signal-to-noise photometry, potentially revealing additional member stars and better defining the underlying stellar sequence. 
However, given the relatively small number of candidate member stars, the extent to which these observations will provide additional constraints remains uncertain.

The discovery of \satname highlights the potential of next-generation imaging surveys, including {\it Euclid}, the Vera C. Rubin Observatory, and the Nancy Grace Roman Space Telescope, to substantially expand the census of Milky Way satellites. As the first of these facilities to deliver a large-scale public data release, {\it Euclid} has already enabled the discovery of four Milky Way satellites, providing an early demonstration of the scientific potential of these surveys. With the increasing sky coverage of future {\it Euclid} data releases, alongside forthcoming observations from Rubin and Roman, we anticipate a substantial increase in the   number of newly discovered faint Milky Way satellites, opening new opportunities to probe the low-luminosity end of the satellite population and test models of galaxy formation and dark matter.

\begin{acknowledgments}
\par A.P.\ thanks Marine Kuna, David Maurin, and Matthieu P\'elissier at LPSC for useful discussions, valuable insights, and their gracious hospitality during his stay in Grenoble.

\par This material is based upon research supported by the Chateaubriand Fellowship of the Office for Science \& Technology of the Embassy of France in the United States. 
A.P. also acknowledges support from the Eckhardt Fellowship at the University of Chicago.
\par C.Y.T., P.S.F., and N.S. acknowledge support from the DiRAC Institute in the Department of Astronomy at the University of Washington.
The DiRAC Institute is supported through generous gifts from the Charles and Lisa Simonyi Fund for Arts and Sciences, Janet and Lloyd Frink, and the Washington Research Foundation. 

\par W.C. gratefully acknowledges support from a Gruber Science Fellowship at Yale University. This material is based upon work supported by the National Science Foundation Graduate Research Fellowship Program under Grant No. DGE2139841. Any opinions, findings, and conclusions or recommendations expressed in this material are those of the author(s) and do not necessarily reflect the views of the National Science Foundation.

\par This work was supported in part by the National Science Foundation AAG program under Grant No.\ AST-2307126, AST-2407526, and AST-2607217. Any opinions, findings, and conclusions or
recommendations expressed in this material are those
of the author(s) and do not necessarily reflect the views of the National Science Foundation.

\par This work has made use of the {\it Euclid} DR1 data from the {\it Euclid} mission of the European Space Agency (ESA), 2026,
\url{[https://doi.org/10.57780/esa-d079c51|https://doi.org/10.57780/esa-d079c51]}.

\par This research has made use of the NASA/IPAC Infrared Science Archive, which is funded by the National Aeronautics and Space Administration and operated by the California Institute of Technology \url{https://doi.org/10.26131/IRSA673}.

\par This work used the resources of the Rubin US Data Facility hosted by the SLAC Shared Science Data Facility (S3DF) at SLAC National Accelerator Laboratory, funded by Department of Energy under Contract No. DE-AC02-76SF00515.

\par This work has made use of data from the European Space Agency (ESA) mission
{\it Gaia} (\url{https://www.cosmos.esa.int/gaia}), processed by the {\it Gaia}
Data Processing and Analysis Consortium (DPAC,
\url{https://www.cosmos.esa.int/web/gaia/dpac/consortium}). Funding for the DPAC
has been provided by national institutions, in particular the institutions
participating in the {\it Gaia} Multilateral Agreement.

\par Fermilab is managed by FermiForward Discovery Group, LLC under Contract No.\  89243024CSC000002 with the U.S. Department of Energy, Office of Science, Office of High Energy Physics. The United States Government retains and the publisher, by accepting the article for publication, acknowledges that the United States Government retains a non-exclusive, paid-up, irrevocable, world-wide license to publish or reproduce the published form of this manuscript, or allow others to do so, for United States Government purposes.

Portions of the code used in this analysis were developed with assistance from the Claude large language model. 
The authors have reviewed and verified the code and take full responsibility for the analyses and results presented in this work.

\end{acknowledgments}
\facilities{Euclid, IRSA, Blanco, Gaia}

\bibliography{main}{}
\bibliographystyle{aasjournalv7}

\appendix
\section{DOLPHOT Photometry}
\label{app:dolphot}
Here we provide several comparisons between MER and \texttt{DOLPHOT} photometry collectively showing that the stellar sample from \texttt{DOLPHOT} extends to fainter objects and exhibits a tighter stellar locus in color space, thereby enabling more robust characterization of \satname.

\begin{figure}[h!]
    \centering
    \includegraphics[width=1\textwidth]{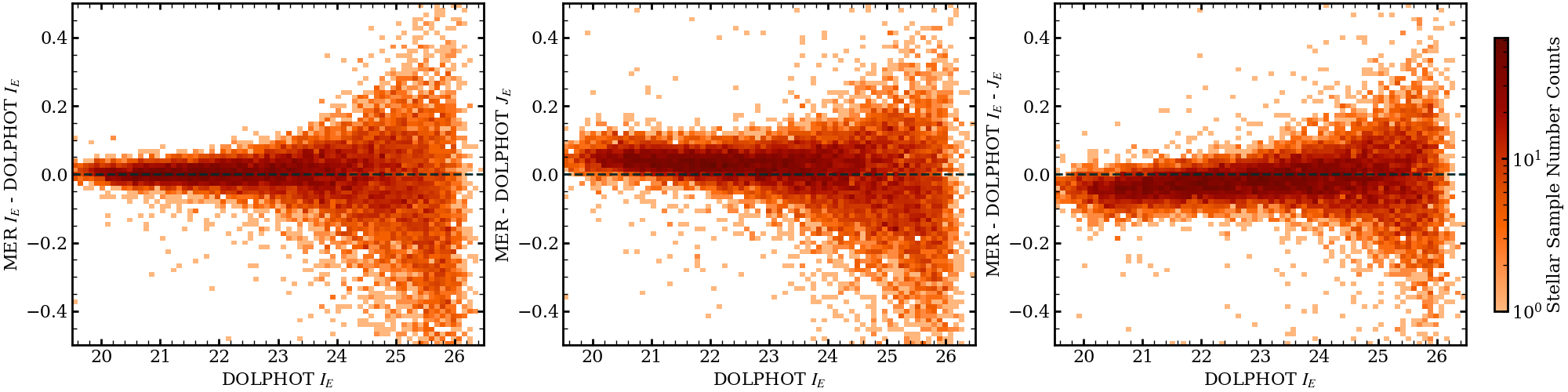}
        \caption{Each panel plots MER - \texttt{DOLPHOT} measurements for different band magnitudes (left and middle panels) or color (right panel) over \texttt{DOLPHOT} $I_E$ magnitude for matched sources. \texttt{FLUX\_VIS\_TO\_J\_TEMPLFIT} was used for the MER $I_E$ band. The horizontal dashed line on all panels represents MER - \texttt{DOLPHOT} = 0.}
    \label{fig:dolphot_vs_mer_perband}
\end{figure}

\begin{figure}[h!]
    \centering
    \includegraphics[width=0.62\textwidth]{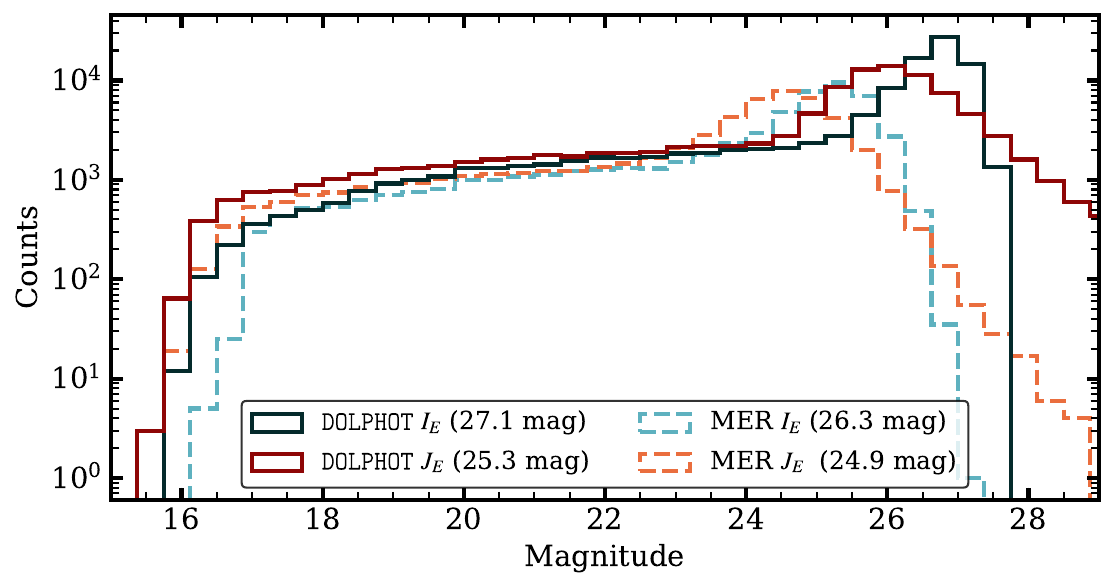}
        \caption{Magnitude distributions of the MER and \texttt{DOLPHOT} star catalogs.
        The legend labels the median $5\sigma$ point-source depth for each histogram. 
        The \texttt{DOLPHOT} photometry is $\sim0.8\magn$ deeper in $I_E$ and $\sim 0.4 \magn$ deeper in $J_E$.
        Note that the $J_E$ histograms do not cut off abruptly at the faint end
        because they are forced photometry measurements.}
        \label{fig:dolphot_metrics_a}
\end{figure}

\begin{figure}[h!]
    \centering
    \includegraphics[width=\textwidth]{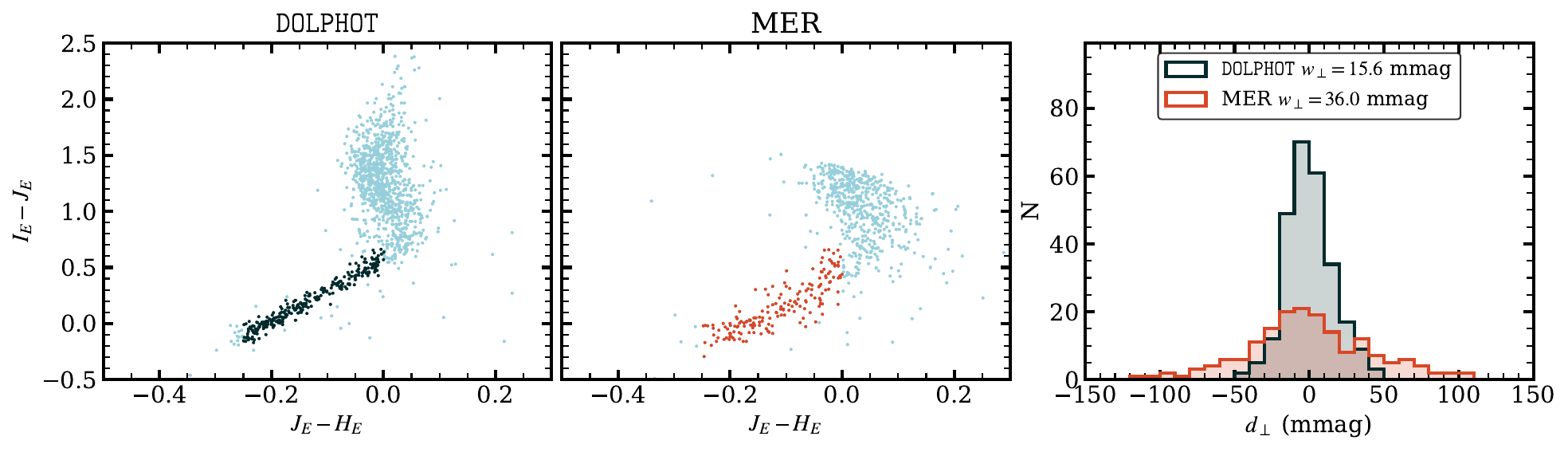}
    \caption{Stellar locus in $J_E - H_E$ vs. $I_E - J_E$ for \texttt{DOLPHOT} (left)
    and MER (middle) stars within $20\asec$ of \satname, and the distribution of
    perpendicular distances from each locus fit (right).}
    \label{fig:dolphot_metrics_b}
\end{figure}

Figure~\ref{fig:dolphot_vs_mer_perband} shows the distributions of the difference of MER and \texttt{DOLPHOT} photometry in the $I_E$, $J_E$ bands and $I_E-J_E$ color as a function of \texttt{DOLPHOT} $I_E$ magnitude.
Figure~\ref{fig:dolphot_metrics_a} shows the distributions of stars selected from the MER and \texttt{DOLPHOT} catalogs.
The legend labels the band and the median $5\sigma$ limiting magnitude for each distribution, calculated empirically by selecting stars with signal to noise ratios between $4.5 < \rm{SNR}<5.5$.
The \texttt{DOLPHOT} photometry is $\sim 0.8 \magn$ deeper in the $I_E$ band and $\sim 0.4 \magn$ deeper in the $J_E$ band.

\begin{figure}[h!]
    \centering
    \includegraphics[width=\textwidth]{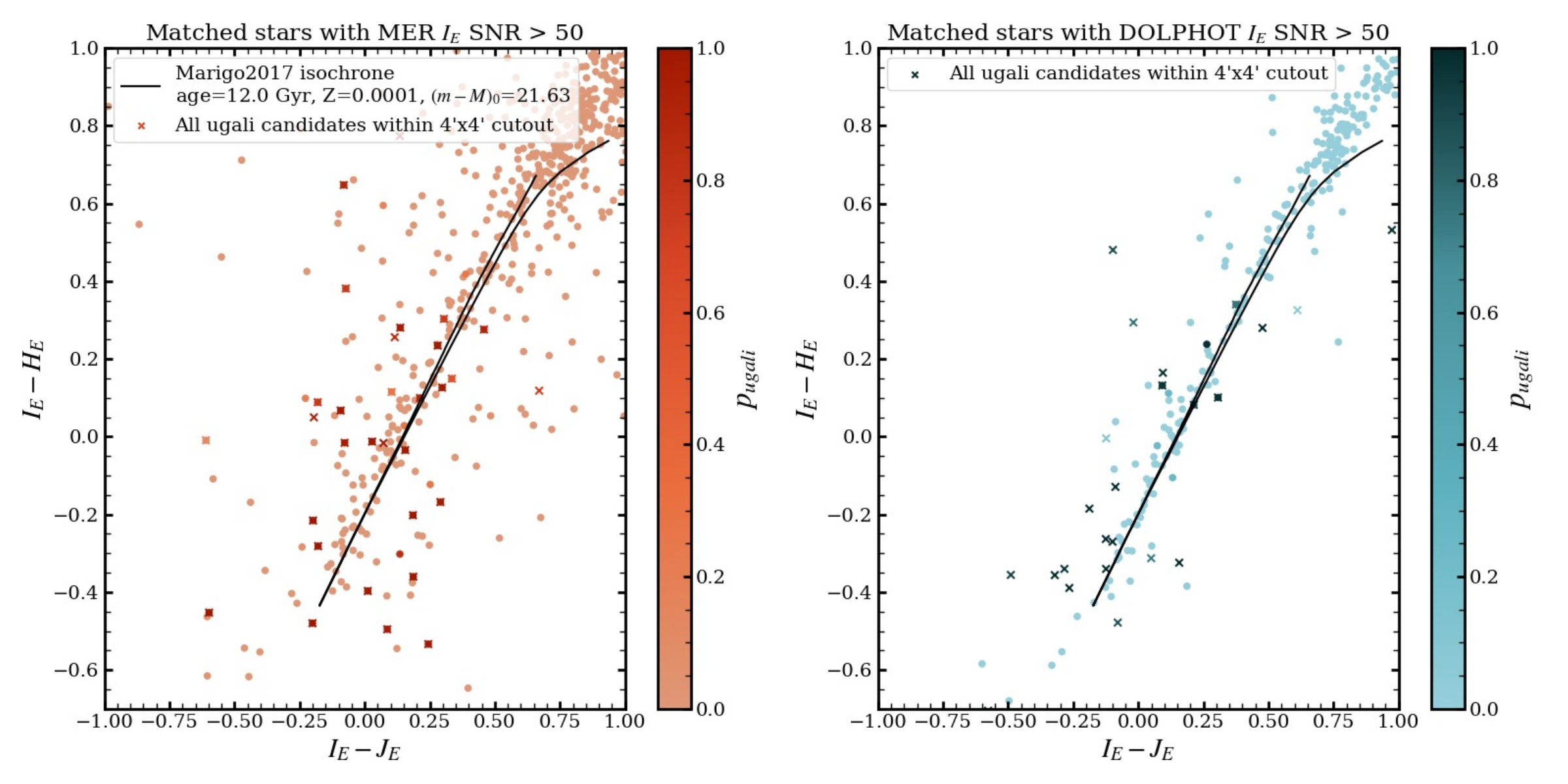}
    \caption{Color-color comparison for MER (left) and \texttt{DOLPHOT} (right) photometry within 1 degree of the center of \satname. In both panels, the circles are objects selected as stars by both MER and \texttt{DOLPHOT} with high signal-to-noise in the $I_E$ band (\texttt{FLUX\_VIS\_TO\_J\_TEMPLFIT} was used for MER SNR selection), and $\times$'s are \texttt{ugali} member-star candidates (defined here as $p_{ugali}>0.05$ and located within the 4 arcmin $\times$ 4 arcmin cutouts). All stars are colored with \texttt{ugali} probability, and both panels are overlaid with a PARSEC isochrone \citep{marigo2017}. Stars in left and right panels are plotted with MER-measured and \texttt{DOLPHOT}-measured photometry, respectively, in $I_E-H_E$ vs.\ $I_E-J_E$ space. \texttt{FLUX\_VIS\_TO\_H\_TEMPLFIT} and \texttt{FLUX\_VIS\_TO\_J\_TEMPLFIT} are used on the $y$- and $x$-axis respectively for MER $I_E$ band.}
    \label{fig:highsig_dolphot_vs_mer_color}
\end{figure}

We perform a stellar locus regression fit (shown in Figure~\ref{fig:dolphot_metrics_b}) on the stellar locus in $J_E - H_E$ vs. $I_E - J_E$ color--color space with both the MER and \texttt{DOLPHOT} catalogs.
The left and middle panels show stars that are selected based on the respective star--galaxy cuts of each catalog, with $\rm{SNR}>50$ in each band.
We then perform $3\sigma$ clipping to remove outliers before fitting a line to the stars lying between $-0.25<J_E-H_E<0$.
Then, we calculate the perpendicular distance $d_\perp$ of each star from the fitted line. 
This distribution is shown in the right panel.
The resulting width ($w_\perp$) of the \texttt{DOLPHOT} stellar locus is roughly half of that in the MER catalog.
Figure~\ref{fig:highsig_dolphot_vs_mer_color} show the stellar locus in the $I_E-H_E$ vs. $I_E-J_E$ color--color space.


\newpage
\section{MCMC Posteriors}
\label{app:mcmc}
\begin{figure}[h!]
    \centering
    \includegraphics[width=0.95\textwidth]{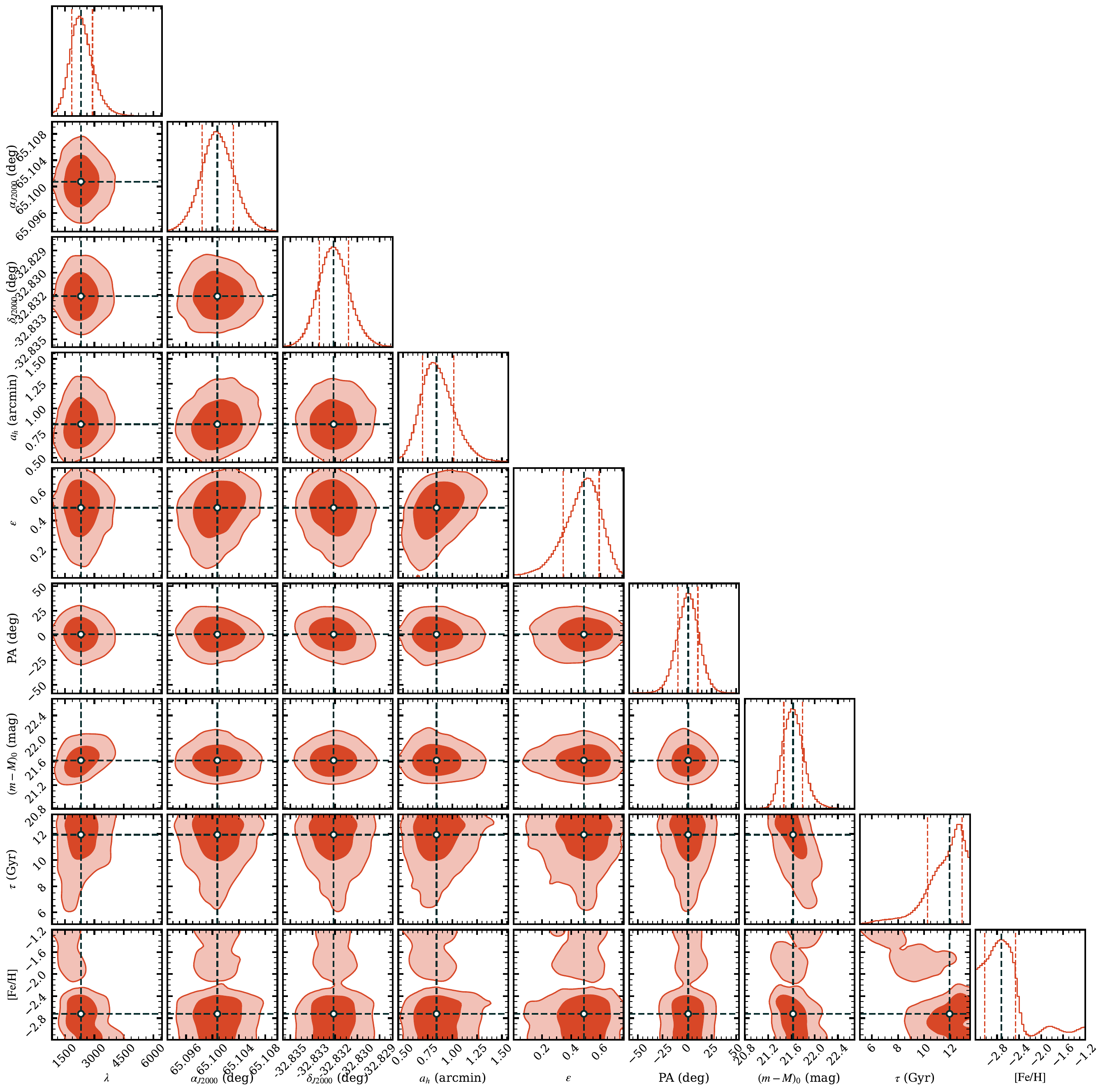}
    \caption{Sampled posterior distributions of the morphological and isochrone parameters of \satname. 
    The nine simultaneously fit parameters are the richness $\lambda$, centroid coordinates ($\alpha_{J2000}, \delta_{J2000}$), angular semi-major axis $a_h$, ellipticity $\varepsilon$, position angle PA, distance modulus $(m-M)_0$, age $\tau$ and metallicity $\rm [Fe/H]$.} 
    \label{fig:mcmc}
\end{figure}

Figure~\ref{fig:mcmc} shows the posterior distributions of the morphological and isochrone parameters of \satname sampled from an MCMC using the \texttt{emcee} package.
The MCMC was sampled with 20 walkers and 8,000 steps after an initial burn-in of 1,000 steps.

\newpage
\section{Eridanus~VI with DES  photometry}
\label{app:des}
\begin{figure}[h!]
    \centering
    \includegraphics[width=0.45\textwidth]{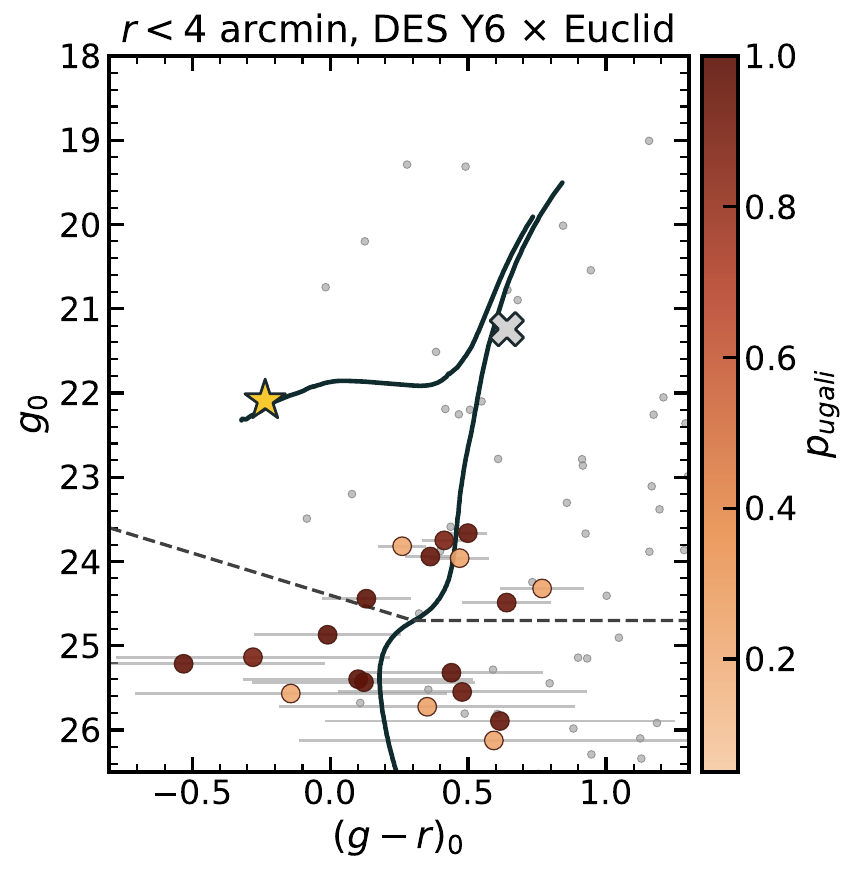}
    \caption{CMD for stars within a $4\amin$ radius of the centroid of \satname with DES Y6 photometry and {\it Euclid} DR1 star--galaxy separation, overlaid with the best-fit isochrone. Colored points with gray error bars indicate stars with 
\texttt{DOLPHOT ugali} membership probabilities of $p > 0.05$, 
while all other stars are shown in gray. As with Figure \ref{fig:diagnostics}, the candidate member blue horizontal branch (BHB) star is marked with a gold star, while the  light-gray $\times$ marker shows a likely foreground star. The dashed lines indicate the DES Y6 magnitude 
limits of $g \sim 24.7$ and $r \sim 24.4$ \citep{Bechtol:2026ApJS..282...62B}.} 
    \label{fig:des}
\end{figure}

 As an additional check of the analysis based on the \texttt{DOLPHOT} photometry, we also analyze the system using
  DES photometry combined with {\it Euclid} star--galaxy separation. We cross-matched the DES Y6 Gold catalogue
  \citep{Bechtol:2026ApJS..282...62B} with the {\it Euclid} DR1 \texttt{DOLPHOT} catalogue, assigning to every DES object the nearest \texttt{DOLPHOT}
  source within $1''$. Photometry is taken from DES (dereddened PSF magnitudes in $g$ and $r$), and only DES objects with
  \texttt{FLAGS\_GOLD}$\,=0$ are used. As shown in Figure~\ref{fig:des}, the candidate member stars are consistent with the isochrone in the DES color--magnitude diagram. Furthermore, the stellar catalog constructed by combining DES photometry with {\it Euclid} star--galaxy separation reveals a clear, compact overdensity of isochrone-selected 
stars at the position of the system. Running \texttt{ugali} on this catalog recovers 
the system with a maximum test statistic of $\mathrm{TS} = 45.9$ 
at a distance modulus of $(m-M)_0 = 21.5$.

One potential member of \satname{} ({\it Euclid} ID: $-651263048328327713$) has  \texttt{DOLPHOT} colors consistent with those of a blue horizontal branch (BHB) star. We matched this source to the DES Y6 Gold object \texttt{COADD\_OBJECT\_ID} 1470606850, with $g_0 = 22.09 \pm 0.01$, $(g-r)_0 = -0.235 \pm 0.022$, and $(i-z)_0 = -0.036 \pm 0.064$. In the $(g-r)_0$ versus $(i-z)_0$ color--color plane, the star lies closer to the locus of high-probability BHB stars than to that of blue stragglers from the DES catalog of \citet{Yu2024ApJ...975...81Y}. 
However, its $(i-z)_0$ uncertainty is comparable to the $\sim$0.05\,mag separation between the two locii, so a robust photometric classification is not possible. 
  If this source is a BHB star, Equation~7 of \citet{Deason2011MNRAS.416.2903D} gives a distance modulus of  $(m-M)_0 \approx 21.5$, consistent with the value of $(m-M)_0 = 21.63 \pm 0.21$ inferred from our Euclid-based morphological fits (which hold even when this candidate is excluded). 
  The source is fainter than the $g_0 < 21$ limit of existing DES BHB catalogs \citep{Yu2024ApJ...975...81Y}, and spectroscopic follow-up is needed to confirm its BHB nature and establish its membership in \satname.

\end{document}

%% file: commands.tex
\usepackage{amsmath}
\usepackage{amssymb}
\usepackage{xspace}
\usepackage{xifthen}
\usepackage{eso-pic}

\definecolor{forestgreen}{HTML}{228B22}
\definecolor{urlblue}{HTML}{000000}

\mathchardef\mhyphen="2D

\newlength{\dhatheight}

\newcommand{\code}[1]{\texttt{#1}\xspace}

\newcommand{\unit}[1]{\ensuremath{\mathrm{\,#1}}\xspace}
\newcommand{\dex}{\unit{dex}}

\newcommand{\Gyr}{\unit{Gyr}}

\newcommand{\degree}{\ensuremath{{}^{\circ}}\xspace}
\newcommand{\degrees}{\degree}

\newcommand{\amin}{\unit{arcmin}}
\newcommand{\asec}{\unit{arcsec}}

\newcommand{\pc}{\unit{pc}}
\newcommand{\kpc}{\unit{kpc}}
\newcommand{\Mpc}{\unit{Mpc}}

\newcommand{\magn}{\unit{mag}}

\newcommand{\e}{\unit{e^{-}}}

\newcommand{\bandvar}[2][]{%
  \ifthenelse{\isempty{#1}}{\var{#2}}{\var{#2\_#1}}%
}

\newcommand{\HEALPix}{\code{HEALPix}}

\newcommand{\var}[1]{\ensuremath{\texttt{\MakeUppercase{#1}}}\xspace}
\newcommand{\nside}{\code{nside}}

\providecommand\physrep{\ref@jnl{Phys.~Rep.}}%
\providecommand\apjs{\ref@jnl{ApJS}}%
\providecommand{\jcap}{\ref@jnl{JCAP}}%


%% file: eridanus_vi_macros.tex
\newcommand{\Distance}{\ensuremath{D_\odot = 211^{+20}_{-17}}}

\newcommand{\Ellipticity}{\ensuremath{\epsilon = 0.49^{+0.11}_{-0.14}}}

\newcommand{\Iau}{Euclid J0420$-$3249}

\newcommand{\MvMartin}{\ensuremath{M_V = -1.8^{+0.5}_{-0.7}}}

\newcommand{\PhysicalSizeRadial}{\ensuremath{r_{1/2} = 37^{+8}_{-7}}}

\newcommand{\SurfaceBrightnessMartin}{\ensuremath{\mu_{V, 1/2} = 29.6^{+0.7}_{-0.8}}}

\newcommand{\satname}{Eridanus~VI\xspace}

%% file: authors.tex
\author[0009-0008-9641-6065]{Aashay Pai}
\email{pai@uchicago.edu}
\affiliation{Department of Physics, University of Chicago, Chicago, IL 60637, USA}
\affiliation{Kavli Institute for Cosmological Physics, University of Chicago, Chicago, IL 60637, USA}
\affiliation{NSF-Simons AI Institute for the Sky (SkAI), 172 E. Chestnut St., Chicago, IL 60611, USA}
\affiliation{Universit\'e Grenoble Alpes, CNRS/IN2P3, LPSC, 53 avenue des Martyrs, F-38026 Grenoble, France}

\author[0000-0003-0478-0473]{Chin~Yi~Tan}
\email{chinyi@uw.edu}
\affiliation{Department of Astronomy and DiRAC Institute, University of Washington, Seattle, WA 98195, USA}

\author[0000-0001-6957-1627]{Peter S. Ferguson}
\affiliation{Department of Astronomy and DiRAC Institute, University of Washington, Seattle, WA 98195, USA}
\email{pferguso@uw.edu}

\author[0000-0002-9873-4226]{Kayleigh Excell}
\email{kexcell@wisc.edu}
\affiliation{Department of Physics, University of Wisconsin-Madison, Madison, WI 53706, USA}

\author[0000-0001-8251-933X]{Alex~Drlica-Wagner}
\email{kadrlica@fnal.gov}
\affiliation{Fermi National Accelerator Laboratory, P.O.\ Box 500, Batavia, IL, 60510, USA}
\affiliation{Kavli Institute for Cosmological Physics, University of Chicago, Chicago, IL 60637, USA}
\affiliation{Department of Astronomy, University of Chicago, Chicago, IL 60637, USA}
\affiliation{NSF-Simons AI Institute for the Sky (SkAI), 172 E. Chestnut St., Chicago, IL 60611, USA}

\author[0000-0003-1697-7062]{William~Cerny}
\email{william.cerny@yale.edu}
\affiliation{Department of Astronomy, Yale University, New Haven, CT 06520, USA}

\author[0000-0001-8156-0429]{Keith Bechtol}
\email{kbechtol@wisc.edu}
\affiliation{Department of Physics, University of Wisconsin-Madison, Madison, WI 53706, USA}

\author[0000-0002-6021-8760]{Andrew~B.~Pace}
\email{pvpace1@gmail.com}
\affiliation{Department of Astronomy, University of Virginia, 530 McCormick Road, Charlottesville, VA 22904, USA}

\author[0000-0003-2497-091X]{Nora Shipp}
\affiliation{Department of Astronomy and DiRAC Institute, University of Washington, Seattle, WA 98195, USA}
\email{nshipp@uw.edu}

\correspondingauthor{ \\ Aashay Pai (\url{pai@uchicago.edu})}